\documentclass[aps,%
reprint,
superscriptaddress,
amsmath,amssymb,floatfix,
prl
]{revtex4-2}
\usepackage{lipsum}
\usepackage{hhline}
\usepackage{upgreek}
\usepackage{orcidlink}

\usepackage{graphicx}
\usepackage{comment}
\usepackage{bm}
\usepackage{xcolor}
\usepackage{makecell}
\usepackage{amsmath,amsfonts,amssymb}
\DeclareMathAlphabet{\mathbbold}{U}{bbold}{m}{n}
\definecolor{darkblue}{rgb}{0,0,0.6}
\usepackage{hyperref}
\hypersetup{colorlinks,linkcolor=darkblue,citecolor=darkblue,urlcolor=darkblue}

\usepackage[normalem]{ulem}

\newcommand{\av}[1]{\left\langle #1\right\rangle}
\newcommand{\dd}{\mathrm d}
\newcommand{\ii}{\mathrm i}

\begin{document}

\title{(Quasi-)Long-Range Order in a Nonequilibrium XY Model with Conserved Noise}

\author{Rapha\"el Maire}
\email{maire@ub.edu}
\affiliation{Department of Condensed Matter, University of Barcelona, 08028 Barcelona, Spain}
\author{Yuta Kuroda}
\email{yuta.kuroda@itp4.uni-stuttgart.de}
\affiliation{Institute for Theoretical Physics IV, University of Stuttgart, Heisenbergstrasse 3, 70569 Stuttgart, Germany}
\begin{abstract}
Nonequilibrium conserved noise, such as that arising in hyperuniform systems, can stabilize long-range translational order in two-dimensional crystals by suppressing long-wavelength fluctuations and thereby bypassing the Hohenberg-Mermin-Wagner theorem.  Here, we apply the same idea to the two-dimensional XY model. While the naive spin-wave approximation does predict long-range order, we find that exponentially rare full turns of the relative angle generate an effective nonconserved white noise that causes orientational correlations to decay algebraically, with an exponent decreasing exponentially with decreasing noise. Suppressing these rare events with local multiplicative noise can stabilize long-range polar order. These results naturally extend to nematic and $p$-atic systems.
\end{abstract}
\maketitle
In two-dimensional equilibrium spin models with short-range interactions and continuous rotational symmetry, gapless spin waves cause correlation functions to decay algebraically, and no true long-range orientational order exists~\cite{mermin1966absence,hohenberg1967existence}. The system then transitions from a phase with quasi-long-range order to one with short-range order, either discontinuously or through defect unbinding via the Berezinskii-Kosterlitz-Thouless (BKT) scenario~\cite{kosterlitz1973ordering,kosterlitz1974critical,nelson1977universal}.

Out of equilibrium, however, activity allows for long-range orientational order, with aligning self-propelled particles displaying true long-range order in two dimensions~\cite{vicsek1995novel,toner1995long,ramaswamy2010mechanics,marchetti2013hydrodynamics}, as nonlinear transport changes the scaling of long-wavelength orientational fluctuations~\cite{toner1998flocks,toner2005hydrodynamics}. Such collective motion has been observed in vibrated grains~\cite{deseigne2010collective,anderson2024traveling} and motile colloids~\cite{bricard2013emergence,iwasawa2021algebraic,jorge2024active}. The exact scaling laws of various flocking models remain under theoretical investigation~\cite{mahault2019quantitative,chate2024dynamic,chen2025inconvenient,jentsch2024new,jentsch2026true,sezik2026large}.

Activity does not always lead to long-range order in two dimensions. Indeed, it has different effects on polar and nematic order, the latter remaining at best quasi-long-ranged in typical active two-dimensional systems~\cite{ginelli2010large,mahault2021long,carenza2025quasi}. In wet active systems, active stresses can even sustain a short-ranged and defect-rich system~\cite{simha2002hydrodynamic,thampi2014instabilities,giomi2015geometry}, as realized in microtubule-motor assemblies~\cite{sanchez2012spontaneous,doostmohammadi2018active}. Disorder may also completely destroy the order~\cite{maitra2020active}. Nonetheless, on a substrate, dry active nematics may retain quasi-long-range order~\cite{maitra2018nonequilibrium,chate2006simple,shankar2018low}, with giant density fluctuations generated by density-orientation coupling~\cite{ramaswamy2003active,narayan2007long,bertin2013mesoscopic}. True long-range nematic order can, however, be stabilized by exchanging momentum and particles with a three-dimensional fluid at an interface~\cite{maitra2023two} or by imposing external shear~\cite{nakano2021long,giomi2022long,giomi2022hydrodynamic}.

Since quasi-long-range order in two-dimensional systems with continuous symmetries arises because of thermal-like excitation of gapless Goldstone modes---spin waves in magnets, phonons in crystals, or director fluctuations in nematics---a different route to ordering is to suppress their long-wavelength random forcing while retaining the equilibrium relaxation dynamics~\cite{galliano2023two,ikeda2024harmonic,maire2024enhancing,kuroda2025long,keta2025long}. Take as an example a thermal crystal with displacement field $\bm u(\bm x,t)$:
\begin{equation}
\gamma\partial_t\bm u = \kappa\bm\nabla^2\bm u + \sqrt{2\gamma k_B T}\bm\xi.
\label{eq:crystal}
\end{equation}
Here $\gamma$ is a friction coefficient, $\kappa$ an elastic constant, $T$ the temperature, and $\bm\xi$ a unit white Gaussian noise. In Fourier space, the elastic restoring term vanishes as $\bm k^2$, while the noise intensity remains finite $|\bm k|^0$. Accordingly, the displacement spectrum diverges as $\bm k\to0$ because the phonons are gapless ($\langle|\bm u(\bm k)|^2\rangle=k_BT/(\kappa \bm k^2)$), and its integral diverges in one and two dimensions, destroying long-range translational order.

\begin{figure*}[ht]
\includegraphics[width=0.9\textwidth]{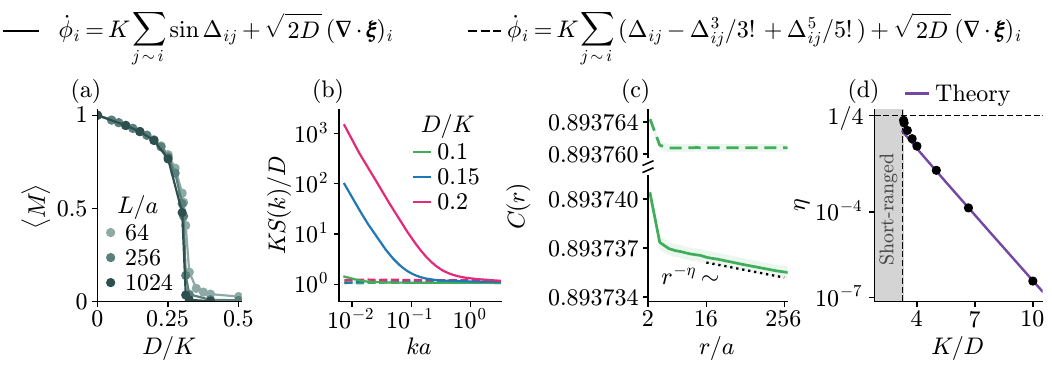}
\caption{Quasi-long-range order in the XY model with conserved noise. (a) Mean magnetization of Eq.~\eqref{eq:model} at various system sizes. (b) Structure factor at $L=1024$ of Eq.~\eqref{eq:model} and its Taylor-expanded version. Here, $\Delta_{ij} = \phi_j-\phi_i$. (c) Correlation function at $D/K=0.1$ for both models at $L=512$ on a log-log scale. (d) Power-law decay exponent of Eq.~\eqref{eq:model} extracted from correlation functions at $L=512$. The theoretical prediction follows from Eq.~\eqref{eq:eta}. The ``Short-ranged'' region extends up to the largest simulated $K/D$ for which $C(r)$ decays exponentially.}
\label{fig:order}
\end{figure*}

If, instead of using thermal noise, we use a nonequilibrium center-of-mass-conserving noise, as recently found in hyperuniform systems~\cite{maire2025hyperuniformity,tjhung2015hyperuniform,hexner2017noise,lei2019hydrodynamics,lei2019nonequilibrium,lei2025non,lei2026designing,guo2026diffusion}, we obtain
\begin{equation}
\gamma\partial_t\bm u = \kappa\bm\nabla^2\bm u + \sqrt{2D}\bm\nabla\cdot\bm\Pi.
\label{eq:noneqcrystal}
\end{equation}
With $\bm\Pi$ a unit white Gaussian tensor noise, the forcing intensity now vanishes as $\bm k^2$, matching the elastic relaxation rate. The stationary spectrum $\langle|\bm u(\bm k)|^2\rangle=D/(\gamma\kappa)$ therefore remains finite as $\bm k\to0$, allowing long-range order even in one and two dimensions within the harmonic description~\cite{ikeda2024harmonic}. Similar mechanisms yield non-rough one-dimensional~\cite{maire2026phase} and two-dimensional~\cite{maire2025hyperuniform} interfaces in phase-separated systems by suppressing the capillary-wave fluctuations that make their equilibrium counterparts rough.

Can the conserved noise in Eq.~\eqref{eq:noneqcrystal} also stabilize long-range order of polar vectors or nematic directors? Here, we show that although conserved noise stabilizes long-range order in the XY model at the spin-wave level, the compactness of the orientation field ultimately destabilizes it. Exponentially rare local full turns of the angle generate effective nonconserved white noise, restoring quasi-long-range order. Accordingly, preventing these events via a local multiplicative noise provides a route to true long-range polar and nematic order.

\emph{Model}---Inspired by biased random organization, including its adaptation to lattice-bound needles~\cite{ai2026absorbing}, we replace center-of-mass-conserving particle displacements~\cite{hexner2017noise,galliano2023two,lei2026designing} with equal and opposite angular kicks on neighboring rotors in an XY model. The phases $\phi_i$ on a lattice of spacing $a$ and size $L$ obey
\begin{equation}
\dot\phi_i=K\sum_{j\sim i}\sin(\phi_j-\phi_i)+\sqrt{2D}(\bm\nabla\cdot\bm\xi)_i,
\label{eq:model}
\end{equation}
where the sum runs over the nearest neighbors of $i$, $K$ is the relaxation rate, and $D$ is the noise strength. The conserved noise is defined as $(\bm\nabla\cdot\bm\xi)_i = \sum_{j\sim i}\xi_{ij}$ with independent unit white Gaussian noises on nearest-neighbor bonds satisfying $\xi_{ij} = - \xi_{ji}$~\cite{cavagna2024from}. The discrete divergence locally conserves $\sum_i\phi_i$ by generating opposite increments at each bond's endpoints. The mismatch between nonconserved relaxation and conserved noise breaks detailed balance since equilibrium would require either nonconserved white noise or an additional Laplacian acting on the deterministic force. 
Note that by introducing the angle $\theta_i=\phi_i/p$ modulo $2\pi/p$ in Eq.~\eqref{eq:model}, one can describe polar vectors ($p=1$), nematic directors ($p=2$), and, more generally, $p$-atic order. The results remain unchanged up to a rescaling $D\to D/p^2$ and $K\to K/p$, and thus we focus on $p=1$ in the following.

In two dimensions, the Hohenberg-Mermin-Wagner theorem forbids spontaneous breaking of continuous symmetries at equilibrium. Instead, below the BKT transition, the equilibrium XY model exhibits the typical Goldstone spectrum divergence $S_\phi(\bm k)=\av{|L^{-1}\sum_i\phi_i e^{-\ii\bm k\cdot\bm r_i}|^2}\propto |\bm k|^{-2}$, much like the model in Eq.~\eqref{eq:crystal}. This makes the orientational order quasi-long-ranged, with algebraically decaying correlations $C(r)=\av{\cos(\phi_{i+r}-\phi_i)}\sim r^{-\eta_{\rm eq}}$ with a non-universal exponent $\eta_{\rm eq}(T) \leq 1/4$ and therefore a global order parameter $M=L^{-2}|\sum_i e^{\ii\phi_i}|$ that vanishes as $L\to\infty$. 
Equivalently, the structure factor $S(\bm k)=\av{|L^{-1}\sum_ie^{\ii\phi_i} e^{-\ii\bm k\cdot\bm r_i}|^2}$ diverges in equilibrium as $S(\bm k)\sim |\bm k|^{\eta_{\rm eq}-2}$.

\begin{figure*}[t]
\centering
\includegraphics[width=0.88\textwidth]{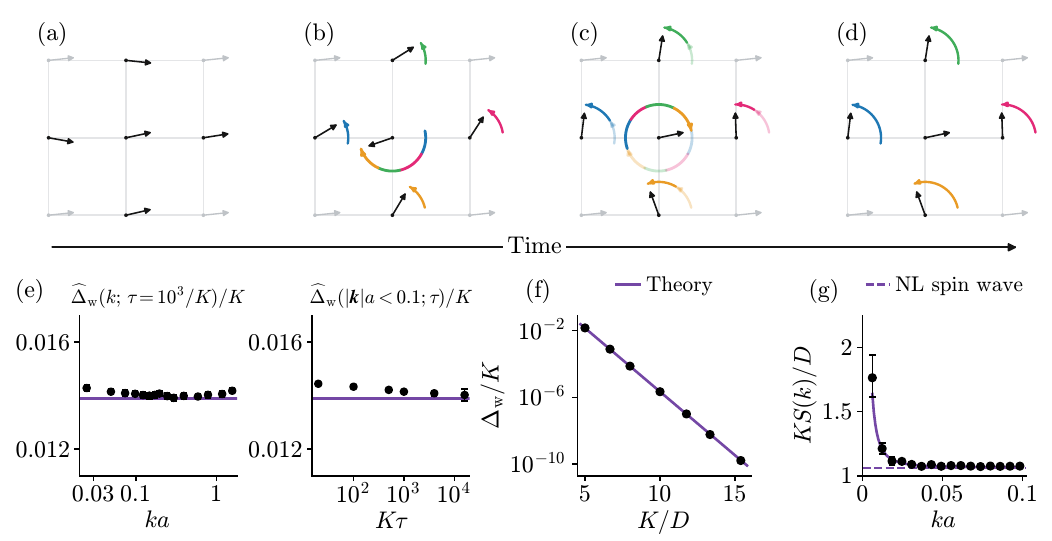}
\caption{Local winding and effective white noise. 
(a--d) A cartoon of a full winding. (e) Signed-winding variance, Eq.~\eqref{eq:estimator}, versus wave number at $K\tau=1000$ and versus integration time ($D=0.2K$, $L=256$). (f) Measured winding intensity compared to the theory in Eq.~\eqref{eq:rate} with $L=1024\sigma$. (g) Structure factor $S(k)$ at $D=0.10K$, $L=1024$, with nonlinear spin-wave background (dashed) and predicted winding contribution added (solid). To be quantitative, we use a nonlinearly corrected version of Eq.~\eqref{eq:winding_spectrum} to evaluate the spin-wave and full $S(k)$ (see Supplemental Material~\cite{SM}).}
\label{fig:winding}
\end{figure*}

As argued in the introduction, the BKT scenario and the quasi-long-range order found at equilibrium need not persist in our nonequilibrium system. At sufficiently low noise, we may try to linearize Eq.~\eqref{eq:model}:
\begin{equation}
\dot\phi_i=K\sum_{j\sim i}(\phi_j-\phi_i)+\sqrt{2D}(\bm\nabla\cdot\bm\xi)_i.
\label{eq:linear_spin_wave_problems}
\end{equation}
Denoting by $\lambda_{\bm k}\sim (a\bm k)^2$ the eigenvalues of the discrete Laplacian, each nonzero Fourier mode $\phi_{\bm k}$ relaxes at rate $K\lambda_{\bm k}$ and experiences noise of variance $2D\lambda_{\bm k}$. Their identical wave-number dependence cancels in the stationary variance, yielding, within the Gaussian approximation, 
\begin{equation}
  \begin{gathered}
S_{\phi}^{\rm sw}(\bm k)=-D/K, \quad C^{\rm sw}(r)=e^{-D/K}, \\ \lim_{L\to\infty}\av{M^{\rm sw}}=e^{-D/(2K)}, \quad S^{\rm sw}(\bm k)=1-e^{-D/K}.
  \end{gathered}
\end{equation}
Hence, according to this theory, unlike at equilibrium, spin-wave fluctuations remain finite at all wavelengths, leading to nondecaying orientational correlations and a nonzero order parameter in the thermodynamic limit. This mechanism parallels the suppression of long-wavelength phonons responsible for long-range translational order in driven two-dimensional crystals~\cite{galliano2023two,ikeda2024harmonic,maire2024enhancing,kuroda2025long,keta2025long}. As long as a base ordered state is assumed, this prediction is robust to perturbative nonlinearities since expanding the sine interaction to any finite order preserves phase conservation. This is unlike Ref.~\onlinecite{maire2025hyperuniformity}, where nonconserving nonlinearities generate effective nonconserved noise. Long-range order is thus perturbatively stable around the spin-wave results.

To test this prediction, we simulate Eq.~\eqref{eq:model} on a square lattice over a range of noise strengths (see Supplemental Material~\cite{SM} for the numerical setup). Figure~\ref {fig:order}(a) shows an appreciable magnetization for $D/K\lesssim 0.3$, suggesting long-range order. However, finite-size magnetization also occurs in the equilibrium BKT phase, where it vanishes only algebraically, $\av{M}\sim L^{-\eta/2}$, making the two scenarios difficult to distinguish. We therefore examine the orientation structure factor in Fig.~\ref{fig:order}(b). While $S(\bm k)$ is nearly flat at intermediate wave numbers, it systematically increases at small $|\bm k|$. Remarkably, this divergence is absent when the sine interaction is replaced by its noncompact quintic expansion (dashed lines). Consistently, Fig.~\ref{fig:order}(c) reveals algebraically decaying correlations $C(r)\sim r^{-\eta}$, with an exponent exponentially suppressed at low noise, $\eta\sim e^{-E^*/D}$ (Fig.~\ref{fig:order}(d)), rather than the equilibrium spin-wave scaling at low temperature $\eta_{\rm eq}\sim T/K$ (yet the large-noise behavior is consistent with a BKT-like transition near the equilibrium value $\eta=1/4$~\cite{kosterlitz1974critical}). Here, $E^*$ is a constant to be determined below. Thus, although its effect is weaker than at equilibrium, noise always destroys long-range order, in disagreement with our spin-wave prediction. The results for the Taylor-expanded XY model suggest a role for nonperturbative effects associated with phase compactness.

\emph{Windings}---Consider the sequence illustrated in Fig.~\ref{fig:winding}(a--d). The conserved noise rotates the central spin in one direction and its neighbors in the opposite direction. After a full $2\pi$ rotation of the phase, the central spin returns to its original orientation, while its neighbors retain the compensating angular shifts. Thus, although the unwrapped phases remain conserved, the physically relevant wrapped phases do not: full rotations effectively bypass the conservation law. This is not an effect that can be captured perturbatively in small $\phi$, and we must find another approach.

To make this explicit, we distinguish the unwrapped angle $\phi_i$, which keeps track of full rotations, from the wrapped angle $s_i\in[-\pi,\pi[$, which does not. Writing $\phi_i=s_i+2\pi n_i$, where the signed integer $n_i$ counts the number of full turns, Eq.~\eqref{eq:model} becomes
\begin{equation}
\dot s_i=K\sum_{j\sim i}\sin(s_j-s_i)+\sqrt{2D}(\bm\nabla\cdot\bm\xi)_i-2\pi\dot n_i.
\label{eq:wrapped}
\end{equation}
The last term records jumps of the phase to another branch cut. At low temperature, and for a region with local average phase at the center of the arbitrarily chosen branch cut (here $\langle s_i\rangle\simeq 0$), the net long-time changes of $n_i$ are dominated by the rare full rotations relative to neighboring spins that we call \emph{windings} and that we observed in Fig.~\ref{fig:winding}(a-d). Thus, while $\sum_i\phi_i$ is conserved, $\sum_i s_i$ need not be.

Each crossing of a branch cut changes $n_i$ by $\pm1$ and gives the wrapped angle a kick of $\mp2\pi$. On sufficiently large scales, it may be reasonable to model the local windings as a noise. To characterize its fluctuation, we introduce the Fourier transform $n_{\bm k}=L^{-1}\sum_i n_i e^{-\ii\bm k\cdot\bm r_i}$ and define
\begin{equation}
\widehat\Delta_{\rm w}(\bm k;\tau)=(2\pi)^2\operatorname{Var}[n_{\bm k}(t+\tau)-n_{\bm k}(t)]/{2\tau}.
\label{eq:estimator}
\end{equation}
In Fig.~\ref{fig:winding}(e), this quantity plateaus at small $\bm k$ and large times, suggesting that $2\pi \dot n$ can be approximated by a Gaussian \emph{white} noise in space and time
\begin{equation}
(2\pi)^2\langle\dot n_i(t)\dot n_j(t')\rangle=2\Delta_{\rm w}\delta_{ij}\delta(t-t'),
\end{equation}
with intensity $\Delta_{\rm w}=\widehat{\Delta}_{\rm w}(\bm k\to 0, \tau\to\infty)$, which remains finite as $\bm k\to0$ (and $\tau\to\infty$), so it dominates the microscopic conserved noise, whose intensity vanishes as $\bm k^2$.

The exponential decrease of $\Delta_{\rm w}$ with decreasing $D$ in Fig.~\ref{fig:winding}(f) suggests that windings are activated events. Indeed, minimizing the full-lattice action in the End Matter gives the winding rate per rotor in one direction  $\nu$ as a nonequilibrium Arrhenius-Eyring-Kramers barrier crossing:
\begin{equation}
\nu=\nu_0\exp(-E^*/D),\quad E^*\simeq1.75K,\quad \nu_0\simeq2.25K,
\end{equation}
where $E^*$ is the minimum-action barrier and $\nu_0$ is the attempt frequency. By symmetry, both winding directions have rate $\nu$. If they occur independently, their contributions to the variance add, giving $2(2\pi)^2\nu\tau$ over a time $\tau$. Equation~\eqref{eq:estimator} then yields
\begin{equation}
\Delta_{\rm w}=(2\pi)^2\nu\simeq 88.83K\times\exp(-1.75K/D),
\label{eq:rate}
\end{equation}
in excellent agreement with Fig.~\ref{fig:winding}(f).

On scales larger than the winding core, Eq.~\eqref{eq:wrapped} can be linearized. Locally, this linearization is better justified than that of Eq.~\eqref{eq:linear_spin_wave_problems}, since the branch cut is chosen relative to the local mean phase, ensuring that neighboring phase differences $s_i-s_j$ remain small except during rare winding events, whose effects are now explicitly captured by the effective winding noise. In a Gaussian approximation of the Poissonian winding, this gives
\begin{equation}
\dot s_{\bm k}\simeq -K\lambda_{\bm k}s_{\bm k}+\sqrt{2D\lambda_{\bm k}}\xi_{\bm k}+\sqrt{2\Delta_{\rm w}}\zeta_{\bm k},
\end{equation}
where the two noises are approximated as independent unit white noises. 
This readily yields the angle structure factor $S_s(\bm k) = \av{|s_{\bm k}|^2} = D/K + \Delta_{\rm w}/(K\lambda_{\bm k})$. 
To leading order in $D/K$, the contribution from the winding noise gives rise to the algebraic correlations observed in Fig.~\ref{fig:order}(d):
\begin{equation}
C(r)\sim r^{-\eta},\qquad \eta=\frac{\Delta_{\rm w}}{2\pi K}\propto \exp(-E^*/D).
\label{eq:eta}
\end{equation}
Any winding therefore destabilizes long-range order. Its exponential smallness explains why the effect is easily missed. Such noise is also expected at equilibrium, where it is completely overwhelmed by the thermal noise. Equivalently, to leading order in $D/K$, the structure factor of the order parameter reads
\begin{equation}
S(\bm k)\simeq\frac{1}{K}\left( D+\frac{\Delta_{\rm w}}{\lambda_{\bm k}^{1-\eta/2}}\right),
\label{eq:winding_spectrum}
\end{equation}
meaning that any finite winding intensity restores the $S(\bm k\to 0)\sim \lambda_{\bm k}^{-1+\eta/2}\sim|\bm k|^{\eta-2}$ divergence at small wave numbers, overwhelming the flat contribution from conserved noise as shown in Fig.~\ref{fig:winding}(g).

\begin{figure}[t]
\centering
\includegraphics[width=\columnwidth]{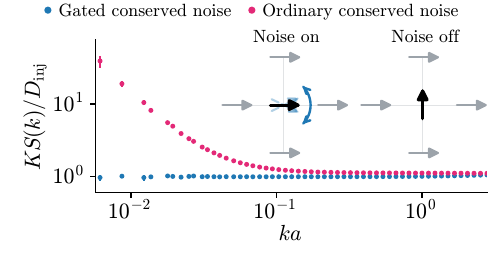}
\caption{Spectra for gated and ordinary conserved XY at $L=1024$. The ``bare noise'' in the gated model is $D=8K$. To compare it to the other model, we measure the average ``injected'' noise $D_{\rm inj}=D\av{g_{ij}^2}\simeq 0.135K$, which is used as the ``bare noise'' for the ordinary model (for which $D\equiv D_{\rm inj}$).}
\label{fig:gated}
\end{figure}

\emph{Prohibiting noise-activated winding}---We have shown that activated winding events generate effective white noise and consequently destroy long-range order. Conversely, if we prohibit each spin from performing full rotations relative to its neighbors, long-range order is expected to be restored. To demonstrate this, we now replace each bond noise in Eq.~\eqref{eq:model} by $g_{ij}(\phi)\xi_{ij}$, where~\cite{SM}
\begin{equation}
g_{ij}=b_i b_j,\qquad b_i=\prod_{\ell\sim i}\cos^2(\phi_\ell-\phi_i).
\end{equation}
The equation is interpreted in the It\^o sense, and the noise on a given bond vanishes for $\phi_{\ell}-\phi_i=\pm\pi/2$. Since $g_{ij}$ depends only on relative angles, global rotational symmetry is preserved. For a smooth initial configuration satisfying $|\phi_j-\phi_i|<\pi/2$ on every bond, no winding can be generated by either noise or deterministic torque (see Fig.~\ref{fig:gated}). Such a system may have nontrivial nonergodic properties. To avoid these problems, we initialize our simulations in a system with a smooth orientation field. Fig.~\ref{fig:gated} shows the simulation results. As expected, the system with the multiplicative noise shows ordering and a flat structure factor, while the system with the regular conserved noise shows the divergence previously found due to winding.

\emph{Discussion}---In this Letter, we showed that while conserved noise suppresses spin waves, it does not need to stabilize long-range order in two dimensions. In our system, full windings of the compact order parameter destroy order at arbitrarily weak noise, exposing a mechanism missed by a spin-wave description. Conversely, preventing these windings with multiplicative noise stabilizes an ordered phase. The same construction extends to nematic orientations by doubling the angle, yielding true long-range nematic order out of equilibrium.

It is interesting to draw a parallel with crystals in two dimensions, which were found to display long-range order when driven by a conserved noise~\cite{galliano2023two}. Its theoretical explanation relies on a defect-free description in which displacement fluctuations are suppressed, leaving unanswered the fate of translational order in large systems, where defects are unavoidable. Indeed, crystalline order also admits a description in terms of a compact variable carried by Burgers vectors. For instance, a coherent slip of an entire row by a lattice vector would provide a collective analogue of a full angular winding. Its cost may grow with system size, suppressing this mechanism at weak driving. However, local plastic rearrangements mediated by dislocation or vacancy motion could remain local and generate an effective nonconserved noise. We believe this is an interesting yet computationally difficult avenue for future work.

The stability of ordered phases against localized excitations is also an issue in nonreciprocal systems~\cite{loos2023long, bandini2025vision}, where defect proliferation can destabilize orientational and translational order~\cite{popli2025ordering,dopierala2025inescapable,guillet2025melting}, even in the absence of noise~\cite{davoyan2026topological}. It is also interesting to note that a similar sensitivity to the nucleation of local events arises in polar flocks, where the nucleation of defects or counterpropagating droplets can destabilize order~\cite{besse2022metastability,benvegnen2023metastability,granek2026how}.

\emph{Acknowledgments}---We thank Ludovic Berthier for useful discussions regarding the BKT transition and hyperuniform systems. We acknowledge the use of the supercomputing cluster of the University of Barcelona: Superfe. Y.K. acknowledges support from the Japan Society for the Promotion of Science (JSPS) through the Overseas Research Fellowships.

\emph{Data availability}---The data supporting the findings of this study are available from the authors upon reasonable request.

\emph{AI use disclosure}---We used ChatGPT (OpenAI, GPT-6 Astra) to assist in writing plotting scripts and developing some simulation scripts. We independently verified its output and take full responsibility for the content of this manuscript.

\bibliography{references}
\section*{End Matter}
\begin{figure*}[t]
\centering
\includegraphics[width=\textwidth]{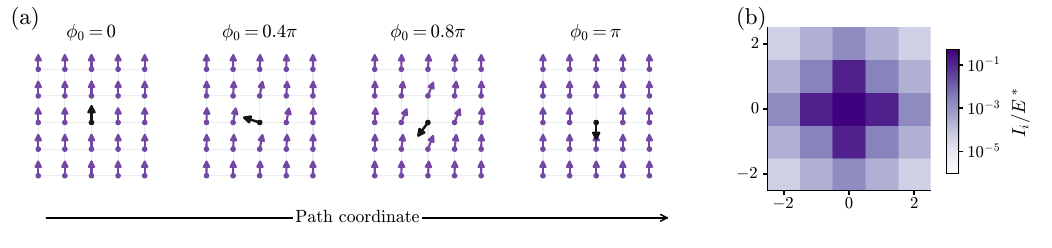}
\caption{Local winding in the full lattice. (a) Configurations near the winding rotor along the optimized path on a $32\times32$ lattice. Angles are shown relative to the mean of the noncentral rotors. (b) Fraction $I_i/E^*$ of the total action assigned to site $i$, with $I_i$ obtained by splitting each bond's integrated cost equally between its endpoints. The central rotor $\phi_0$ is the one performing the winding.}
\label{fig:path}
\end{figure*}

\emph{Full winding}---At low noise, windings are rare, local, and approximately independent. Starting from the ordered state $\phi_i=0$, for all $i$, a winding corresponds to a full turn of one rotor, $\phi_j:0\to2\pi$ for only one given $j$, allowing the surrounding rotors to move during the event. We model these events as spatially uncorrelated Poisson processes with a rate
\begin{equation}
\nu = \nu_0\exp{(-E^*/D)}.
\end{equation}
We seek the least costly path (that will always be approximately followed at low noise) that realizes this winding and the corresponding barrier $E^*$.

\emph{Rough estimate of the winding noise}---Consider the winding of a single rotor, $\psi=\phi_{i=0}$. For a crude estimate of its cost, we hold the surrounding rotors fixed at $\phi_{i\neq 0}=0$. This approximation neglects the opposite kicks they receive from the conserved noise. The central phase then obeys $\dot\psi=-zK\sin\psi+\sqrt{2zD}\zeta$, where $\zeta$ is a unit white Gaussian noise and $z$ is the lattice coordination number. This single-rotor dynamics admits an equilibrium description with Hamiltonian $H(\psi)=-zK\cos\psi$ and effective temperature $zD$. A full winding takes $\psi$ from $0$ to $2\pi$, but only crossing the barrier at $\psi=\pi$ is activated, while the subsequent motion toward $2\pi$ is relaxational. Thus,
\begin{equation}
{E^*}/{D}={(H(\pi)-H(0))}/{zD}={2K}/{D}.
\end{equation}
This gives $E^*=2K$, close to the value $E^*\simeq1.75K$ obtained below when the surrounding rotors are allowed to move.

\emph{Accounting for neighbors}---We now make our analysis more precise by accounting for neighbors by retaining the central angle $\psi$ and the mean angle $c$ of its $z$ nearest neighbors. Approximating their torques by a common angle $c$ and the next-nearest neighbors by an aligned bath gives
\begin{align}
\dot\psi &=-zK\sin(\psi-c)+\eta_\psi,\\
 \dot c &=K[\sin(\psi-c)-(z-1)\sin c]+\eta_c.
\end{align}
The projected bond noises retain their anticorrelation:
\begin{equation}
\left\langle
\begin{pmatrix}
\eta_\psi(t)\\
 \eta_c(t)
\end{pmatrix}
\begin{pmatrix}
\eta_\psi(t')&\eta_c(t')
\end{pmatrix}
\right\rangle =2D
\begin{pmatrix}
z&-1\\
 -1&1
\end{pmatrix}
\delta(t-t').
\end{equation}
The activation rate $\nu$ is determined by the most probable path from $\bm X=(\psi,c) = (0,0)$ to $\bm X=(\pi,0)$.
Writing drift $\bm b(X)$ and covariance matrix $2DM$, the activation cost is thus obtained by minimizing the Onsager-Machlup action~\cite{freidlin1998random}:
\begin{equation}
E^* =\min_{\bm X:(0,0)\to(\pi,0)} \frac{1}{4}\int (\dot{\bm X}-\bm b)^{\mathsf T}M^{-1}(\dot {\bm X}-\bm b)dt,
\label{eq:reduced_action}
\end{equation}
where the minimization also includes the traversal time, and $c=0$ imposes that the nearest neighbors have relaxed their orientations to the surrounding bath (in practice, due to $\phi_i$ conservation, it cannot be exactly $c=0$ in a finite system, as we will make explicit later). To obtain an analytical result, set the reduced time $\tau=zKt$ and reduced mean angle $y=cz$. Equation~\eqref{eq:reduced_action} then yields:
\begin{equation}
\begin{aligned}
\frac{E^*}{K}=& \min\Biggl\{\frac{1}{4}\int \left[\psi'+\sin\left(\psi-\frac{y}{z}\right)\right]^2d\tau\\
 & + \frac{1}{4(z-1)} \int \left[y'+\psi'+(z-1)\sin\frac{y}{z}\right]^2d\tau \Biggr\}\\
 =&\min \Biggl\{2+\frac{1}{4}\int(\psi'-\sin\psi)^2d\tau\\
 &+\frac{1}{4z}\int\Bigl[(y'+y+\psi')^2-2(\psi'+\sin\psi)y\cos\psi\Bigr]d\tau \Biggr\}\\
 & + \mathcal O(z^{-2}).
\end{aligned}
\label{eq:large_z}
\end{equation}
At order $\mathcal O(z^{0})$, the uphill path obeys $\psi'=\sin\psi$, hence $\psi=2\arctan e^\tau$. Using this $\mathcal O(z^0)$ solution in Eq.~\eqref{eq:large_z} is enough to obtain the action to order $\mathcal O(z^{-1})$:
\begin{equation}
\frac{E^*}{K} =2+\frac{1}{z}\min_{y(\pm\infty)=0} \int_{-\infty}^{\infty} \left[\frac{(y'+y+s)^2}{4}-s'y\right]d\tau,
\end{equation}
with $s(\tau)\equiv\sin\psi=\operatorname{sech}\tau$. The functional minimization yields the Euler-Lagrange equation: $-y''+y=3s'-s$. Substituting its decaying solution into the action gives
\begin{equation}
\frac{E^*}{K} =2-\frac{4-\pi^2/3}{z}+\mathcal O(z^{-2})\overset{z=4}{\simeq} 1.82.
\end{equation}
Hence, by accounting for nearest-neighbor interactions, we got closer to the full result $E^*\simeq 1.75K$, which we now proceed to compute.

\emph{Full lattice}---We now let all rotors move. Write $\dot\phi_i=b_i+\eta_i$, with $b_i=K\sum_{j\sim i}\sin(\phi_j-\phi_i)$. Denoting the lattice Laplacian by $(\Delta f)_i=\sum_{j\sim i}(f_j-f_i)$, the noise covariance is
\begin{equation}
\langle\bm\eta(t)\bm\eta^{\mathsf T}(t')\rangle=-2D\Delta\delta(t-t').
\end{equation}
This generalizes the noise covariance of the two-angle calculation above. For a path $\bm\phi(t)$, the low-noise probability scales as $\exp[-I/D]$, with
\begin{equation}
I[\bm\phi]=-\frac{1}{4}\int (\dot{\bm\phi}-\bm b)^{\mathsf T}\Delta^{-1}(\dot{\bm\phi}-\bm b)\dd t.
\label{eq:action}
\end{equation}
Here $\Delta^{-1}$ denotes the inverse Laplacian with the uniform mode excluded. As before, minimizing over the path and its duration gives the winding barrier $E^*$. Starting from $\phi_i=0$, we seek a path to the configuration
\begin{equation}
\phi_0=\pi(1-1/L^2),\qquad \phi_{i\neq 0}=-\pi/L^2.
\end{equation}
The shift $-\pi/L^2$ ensures $\sum_i\phi_i=0$. Crossing this barrier allows deterministic relaxation to complete the winding.

Numerically minimizing the action Eq.~\eqref{eq:action} using the Geometric Minimum Action Method~\cite{heymann2008geometric} gives $E^*\simeq1.7527K$ for a $32\times32$ square lattice (increasing the system size changes the result by a value $<10^{-6}$). Figure~\ref{fig:path}(a) shows the optimized path found by the algorithm. We see that the event is very localized, as is also apparent in Fig.~\ref{fig:path}(b), where we show that $\gtrsim 99\%$ of the contribution to the action lies within the nearest and next-to-nearest neighbors.

\emph{Attempt rate}---We obtain $\nu_0$ from the flux of completed windings divided by the population near alignment, using the weak-noise escape method of Ref.~\onlinecite{bouchet2016generalisation}. This includes fluctuations around the optimized path in Fig.~\ref{fig:path}(a).

Write $\rho(\bm\phi)\propto h(\bm\phi)e^{-V(\bm\phi)/D}$, where $V$ is the minimum action from alignment and $h$ is the remaining probability amplitude. The curvature $\mathsf Q_{ij}=\partial_{\phi_i}\partial_{\phi_j}V$ measures the quadratic cost of nearby paths. Near alignment, the spin-wave result gives $V\simeq K\bm\phi^2/2$, hence $\mathsf Q_a\equiv\mathsf Q(\bm0)=K\mathsf I$ and $h(\bm0)=1$. Following Ref.~\onlinecite{bouchet2016generalisation}, we evaluate the rate of change of $\mathsf Q$ and $h$ along the optimized path starting from an aligned state and ending with a winding:
\begin{equation}
\begin{gathered}
\dot{\mathsf Q}=-J^{\mathsf T}\mathsf Q-\mathsf QJ +2\mathsf Q\Delta\mathsf Q-\sum_i(\partial_{\phi_i} V)\operatorname{Hess}_{\bm\phi}b_i,\\
 {\dot h}/{h}=-\operatorname{tr}J+\operatorname{tr}(\Delta\mathsf Q),
\end{gathered}
\label{eq:transport}
\end{equation}
Here $J_{ij}=\partial b_i/\partial\phi_j$ and $[\operatorname{Hess}_{\bm\phi}b_i]_{jk}=\partial_{\phi_j}\partial_{\phi_k}b_i$. Luckily, there is no need to reconstruct the full function $V$ to solve Eq.~\eqref{eq:transport}, since its gradient along the optimal path $\bm\phi^*(t)$ is given by $\nabla_{\bm\phi}V|_{\bm\phi=\bm\phi^*(t)}=-\Delta^{-1}[\dot{\bm\phi}^*(t)-\bm b(\bm\phi^*(t))]/2$.

A Kramers crossing calculation then gives~\cite{bouchet2016generalisation,maier1997limiting} (accounting also for the conserved uniform mode):
\begin{equation}
\nu_0=\frac{\lambda_u}{2\pi} \lim_{t\to\infty}h(t) \sqrt{\frac{\det\mathsf Q_a}{|\det\mathsf Q(t)|}},
\end{equation}
Here $\lambda_u$ is the unstable growth rate at the barrier. Since $h$ and $\det\mathsf Q$ both vanish at the endpoint, we must evaluate their combined limit~\cite {maier1997limiting}. We then obtain $\nu_0\simeq2.2493K$ with $\lambda_u\simeq4.6611K$.

\clearpage
\onecolumngrid
\setcounter{page}{1}
\renewcommand{\thepage}{S\arabic{page}}
\setcounter{section}{0}
\setcounter{secnumdepth}{2}
\setcounter{equation}{0}
\setcounter{figure}{0}
\setcounter{table}{0}
\renewcommand{\thesection}{\arabic{section}}
\renewcommand{\thesubsection}{\thesection.\arabic{subsection}}
\renewcommand{\theequation}{S\arabic{equation}}
\renewcommand{\thefigure}{S\arabic{figure}}
\renewcommand{\thetable}{S\arabic{table}}
\renewcommand{\theHsection}{supp.\arabic{section}}
\renewcommand{\theHequation}{supp.\arabic{equation}}
\renewcommand{\theHfigure}{supp.\arabic{figure}}
\begin{center}
{\large\bfseries Supplemental Material}
\end{center}

\section{Simulation methods}

We simulate $L^2$ rotors on a periodic square lattice, using $a=K=1$ numerically. At each integration step $n\to n+1$, we compute the following:
\begin{equation}
 \begin{gathered}
 \phi_i^{n+1} = \phi_i^n +\dd t K\sum_{j\sim i} f(\phi_j^n-\phi_i^n)+\chi_i^n, \qquad  
 \chi_i^n = \sqrt{2D\dd t}\sum_{j\sim i}g_{ij}^n\xi_{ij}^n,\qquad  \left\langle \xi_{ij}^{n}\,\xi_{k\ell}^{m} \right\rangle = \delta_{nm} \left(\delta_{ik}\delta_{j\ell} - \delta_{i\ell}\delta_{jk}\right)\\
   g_{ij}^n = \begin{cases}
   1 & \text{(additive noise)},\\
   b_i^n b_j^n, \quad b_i^n=\prod_{\ell\sim i}\cos^2(\phi_\ell^n-\phi_i^n),~~~& \text{(gated noise)},
 \end{cases}, \quad 
 f(u) = \begin{cases}
   \sin u & \text{(sine interaction)},\\
   u-u^3/3!+u^5/5! & \text{(Taylor)},
 \end{cases}
 \end{gathered}
\end{equation}
with $\dd t$ the timestep. To generate the noise, we draw at each step a random Gaussian number for each \emph{directed} bond, say $(i, j)$: $\xi_{ij}$ and assign to $(j, i)$ its opposite: $\xi_{ji}=-\xi_{ij}$.   

We use $\dd t=10^{-2}/K$ for sine interactions, $5\times 10^{-3}/K$ for its Taylor expansion and $5\times 10^{-4}/K$ for the gated model (where in all simulations we counted only 2 spurious windings because of the finite $K\dd t$). Each point is obtained from 3 to 30 independent noise realizations, with simulation times ranging from $10^6/K$ to $3\times 10^8/K$. Error bars are estimated from independent realizations.

\section{Nonlinear spin-wave structure factor}

We compute perturbative corrections to the harmonic spin-wave structure factor roughly following the presentation of Ref.~\onlinecite{an2021evolution}. The resulting computations are analogous to the ones in Appendix~E of Ref.~\onlinecite{maire2025hyperuniformity}.

We compute the regular spin-wave contribution about a smooth ordered state, with the uniform phase fixed. The order parameter is $q_i=e^{\ii\phi_i}$, with structure factor
\begin{equation}
S^{\rm sw}(\bm k)=\av{|q_{\bm k}|^2},\qquad q_{\bm k}=L^{-1}\sum_i e^{\ii\phi_i}e^{-\ii\bm k\cdot\bm r_i}, \qquad \bm k\neq0.
\end{equation}
We define the noise intensity $x=D/K$ and $\Delta_{ij}=\phi_j-\phi_i$. The equation of motion through quintic order is
\begin{equation}
    \dot\phi_i=K\sum_{j\sim i}\left(\Delta_{ij}-\frac{\Delta_{ij}^3}{3!}+\frac{\Delta_{ij}^5}{5!}+\cdots\right)+\sqrt{2D}(\bm\nabla\cdot\bm\xi)_i .
    \label{eq:quintic}
\end{equation}
We use the Fourier transform $\phi_{\bm k}=L^{-1}\sum_i\phi_i e^{-\ii\bm k\cdot\bm r_i}$ on a periodic square lattice of $L^2$ sites and denote a transform over site $i$ by $[\cdot]_{\bm k}$. To evaluate $S^{\rm sw}$, we first compute the unwrapped angle structure factor $S_{\phi}(\bm k)=\av{|\phi_{\bm k}|^2}$ for $\bm k\neq0$. Its stationary equation follows from Eq.~\eqref{eq:quintic}, with $\lambda_{\bm k}=4\sin^2(k_xa/2)+4\sin^2(k_ya/2)$.
\begin{equation}
    0=-2K\lambda_{\bm k}S_{\phi}(\bm k)+2D\lambda_{\bm k}-\frac{2K}{3!}\operatorname{Re}\av{\phi_{\bm k}^*\left[\sum_{j\sim i}\Delta_{ij}^3\right]_{\bm k}} + \frac{2K}{5!}\operatorname{Re}\av{\phi_{\bm k}^*\left[\sum_{j\sim i}\Delta_{ij}^5\right]_{\bm k}}+\mathcal O(Kx^4).
    \label{eq:variance}
\end{equation}
A typical angle is of order $\sqrt{x}$, so the cubic and quintic averages start at orders $x^2$ and $x^3$, respectively. 

We need to compute the nonlinear averages:
\begin{equation}
\av{\phi_l\Delta_{ij}^3}=3v\av{\phi_l\Delta_{ij}}+\av{\phi_l\Delta_{ij}^3}_{\rm c}, \qquad \av{\phi_l\Delta_{ij}^5}=15v^2\av{\phi_l\Delta_{ij}}+\mathcal O(x^4), \qquad v=\av{\Delta_{ij}^2},
\label{eq:moments}
\end{equation}
for a site $l$, where we have decomposed the average into connected and disconnected parts. The disconnected terms in Eq.~\eqref{eq:variance} are easily found:
\begin{equation}
\frac{1}{L^2}\sum_{l,i}\sum_{j\sim i} e^{\ii\bm k\cdot(\bm r_l-\bm r_i)}\av{\phi_l\Delta_{ij}} = \av{\phi_{\bm k}^*\left[\sum_{j\sim i}\Delta_{ij}\right]_{\bm k}} = -\lambda_{\bm k}S_{\phi}(\bm k).
\end{equation}
The connected part of the four-point correlation function requires more work. The cubic term in Fourier space reads:
\begin{equation}
  \begin{gathered}
    -\frac{K}{3!}\left[\sum_{j\sim i}\Delta_{ij}^3\right]_{\bm k} = \frac{K}{3!L^2}\sum_{\bm p,\bm q}V\,\phi_{\bm p}\phi_{\bm q}\phi_{\bm l}, \qquad V=\sum_{\mu=x,y}g_\mu^*(\bm k)g_\mu(\bm p)g_\mu(\bm q)g_\mu(\bm l),\\
    \bm l=\bm k-\bm p-\bm q, \qquad g_\mu(\bm p)=1-e^{\ii p_\mu a}.
  \end{gathered}
\end{equation}
Multiplying the cubic Fourier term by $\phi_{\bm k}^*=\phi_{-\bm k}$ yields the term in Eq.~\eqref{eq:moments}:
\begin{equation}
    \av{\phi_{\bm k}^*\left[\sum_{j\sim i}\Delta_{ij}^3\right]_{\bm k}}_{\rm c} = -\frac{1}{L^2}\sum_{\bm p,\bm q}V C_4, \qquad C_4=\av{\phi_{-\bm k}\phi_{\bm p}\phi_{\bm q}\phi_{\bm l}}_{\rm c}.
\end{equation}
With the lower-order averages evaluated in the stationary harmonic theory, the equation for the connected four-point correlation function $C_4$ is
\begin{equation}
\dot C_4=-K\Lambda C_4+\frac{4Kx^3}{L^2}V^*+\mathcal O(Kx^4), \qquad  \Lambda=\lambda_{\bm k}+\lambda_{\bm p}+\lambda_{\bm q}+\lambda_{\bm l}.
\end{equation}

Hence, the angle structure factor satisfies:
\begin{align}
\left(1-\frac v2+\frac{v^2}{8}\right)S_{\phi}(\bm k) &= x+\frac{1}{3!L^2\lambda_{\bm k}}\sum_{\bm p,\bm q}\operatorname{Re}(V C_4)+\mathcal O(x^4),
\label{eq:sw}\\
\Lambda C_4 &= \frac{4x^3}{L^2}V^*+\mathcal O(x^4).
\label{eq:c4}
\end{align}
The bond variance is obtained from the same spectrum:
\begin{equation}
v=\frac{2}{L^2}\sum_{\bm k\neq 0}\bigl[1-\cos(\bm k\cdot(\bm r_j-\bm r_i))\bigr]S_{\phi}(\bm k).
\end{equation}

\subsection{Harmonic spectrum at order \texorpdfstring{$x$}{x}}

In Eq.~\eqref{eq:sw}, $v=\mathcal O(x)$ and the connected term starts at $x^3$. At leading order, this gives $S_{\phi}(\bm k)=x+\mathcal O(x^2)$ and hence $v=2x+\mathcal O(x^2)$. Since $q_{\bm k}=\ii\phi_{\bm k}+\mathcal O(x)$ for $\bm k\neq0$, the measured spectrum also satisfies $S^{\rm sw}(\bm k)=x+\mathcal O(x^2)$.

\subsection{First correction at order \texorpdfstring{$x^2$}{x²}}

Insert the harmonic value of $v$ in the term $-vS_{\phi}/2$. Equation~\eqref{eq:sw} becomes $(1-x)S_{\phi}=x+\mathcal O(x^3)$. Thus $S_{\phi}(\bm k)=x+x^2+\mathcal O(x^3)$ and $v=2(x+x^2)+\mathcal O(x^3)$. Expanding $e^{\ii\phi}$ and performing the Gaussian contractions gives
\begin{equation}
S^{\rm sw}(\bm k)=S_{\phi}(\bm k)-\frac{x^2}{2}+\mathcal O(x^3) =x+\frac{x^2}{2}+\mathcal O(x^3).
\end{equation}

\subsection{Spectrum through order \texorpdfstring{$x^3$}{x³}}

Now use $v=2(x+x^2)+\mathcal O(x^3)$ in the prefactor of Eq.~\eqref{eq:sw}, which becomes $1-x-x^2/2+\mathcal O(x^3)$. Its inverse gives $x+x^2+3x^3/2$ when multiplied by $x$. Substituting $C_4=4x^3V^*/(L^2\Lambda)+\mathcal O(x^4)$ from Eq.~\eqref{eq:c4} adds the connected contribution $(2/3)x^3I(\bm k)$. The angle spectrum is
\begin{equation}
S_{\phi}(\bm k)=x+x^2+\left[\frac32+\frac23 I(\bm k)\right]x^3+\mathcal O(x^4), \qquad I(\bm k)=\frac{1}{L^4\lambda_{\bm k}}\sum_{\bm p,\bm q}\frac{|V|^2}{\Lambda}.
\end{equation}

To evaluate the small-$k$ limit of $I(\bm k)$, we may take $\bm k=(k,0)$. Then $g_y(\bm k)=0$ and $\lambda_{\bm k}=|g_x(\bm k)|^2$, so the external factor $|g_x(\bm k)|^2$ in $|V|^2$ cancels against $\lambda_{\bm k}$. The remaining numerator is $|g_x(\bm p)g_x(\bm q)g_x(\bm l)|^2$. As $\bm k\to0$, $\bm l\to-\bm p-\bm q$ and $\lambda_{\bm k}\to0$. In the limit $L\to\infty$, each momentum sum becomes a Brillouin-zone integral, which we numerically evaluate
\begin{equation}
I(0^+)=\int_{\rm BZ}\frac{a^2\,\dd^2p}{(2\pi)^2}\frac{a^2\,\dd^2q}{(2\pi)^2}\frac{|g_x(\bm p)g_x(\bm q)g_x(\bm p+\bm q)|^2}{\lambda_{\bm p}+\lambda_{\bm q}+\lambda_{\bm p+\bm q}}\simeq 0.44866.
\end{equation}
To obtain the structure factor $S^{\rm sw}$, we expand the observable itself:
\begin{equation}
q_{\bm k}=\ii\phi_{\bm k}-\frac{[\phi^2]_{\bm k}}{2} -\frac{\ii[\phi^3]_{\bm k}}{3!} +\frac{[\phi^4]_{\bm k}}{4!} +\frac{\ii[\phi^5]_{\bm k}}{5!}+\cdots, \qquad \bm k\neq0.
\end{equation}
The mixed sine--cosine terms vanish by phase-inversion symmetry. Define
\begin{equation}
\mathcal K_{mn}(\bm k)=\sum_{\bm r}e^{-\ii\bm k\cdot\bm r} \av{\phi_0^m\phi_{\bm r}^n}_{\rm c},\qquad m+n=4,
\end{equation}
where the subscript denotes the connected cumulant of all four angle factors. Using $\av{\phi_i^2}=x+x^2+\mathcal O(x^3)$, the observable expansion gives
\begin{equation}
S^{\rm sw}(\bm k) =S_{\phi}(\bm k) -\frac13\operatorname{Re}\av{\phi_{\bm k}^*[\phi^3]_{\bm k}} +\frac14\av{|[\phi^2]_{\bm k}|^2} +\frac{x^3}{6}+\mathcal O(x^4) =S_{\phi}(\bm k)-\frac{x^2}{2}-\frac56x^3 -\frac13\mathcal K_{31}(\bm k) +\frac14\mathcal K_{22}(\bm k)+\mathcal O(x^4).
\label{eq:spin_conversion}
\end{equation}
Here the sixth-order Gaussian contractions contribute
$(15/36+15/60-12/24)x^3=x^3/6$.

At order $x^3$, $\mathcal K_{31}(\bm k)$ vanishes as $\bm k\to0$. Equation~\eqref{eq:c4} gives
\begin{equation}
\mathcal K_{22}(0^+) =2x^3\int_{\rm BZ}\dfrac{a^2\dd^2p}{(2\pi)^2}\dfrac{a^2\dd^2q}{(2\pi)^2} \frac{\sum_{\mu=x,y}|g_\mu(\bm p)|^2|g_\mu(\bm q)|^2} {\lambda_{\bm p}+\lambda_{\bm q}}+\mathcal O(x^4) =x^3J+\mathcal O(x^4),
\end{equation}
with
\begin{equation}
J=\int_{\rm BZ}\dfrac{a^2\dd^2p}{(2\pi)^2}\dfrac{a^2\dd^2q}{(2\pi)^2} \frac{\lambda_{\bm p}\lambda_{\bm q}} {\lambda_{\bm p}+\lambda_{\bm q}} \simeq1.7245010166.
\end{equation}
Combining this result with Eq.~\eqref{eq:spin_conversion}, the measured long-wavelength spin-wave plateau is therefore
\begin{equation}
S^{\rm sw}(0^+) =x+\frac{x^2}{2} +\left[\frac{2}{3}+\frac{2}{3} I(0^+)+\frac J4\right]x^3+\mathcal O(x^4) =  \frac DK+\frac{1}{2}\left(\frac DK\right)^2 +1.3969008486\left(\frac DK\right)^3 +\mathcal O\left(\left(\dfrac{D}{K}\right)^4\right).
\end{equation}

\end{document}